\documentclass[%
aps, 
superscriptaddress,
 amsmath,amssymb,
reprint,%
onecolumn]{revtex4-2}
\usepackage{amsmath, amssymb, amscd, amsthm, amsfonts}
\usepackage{graphicx}% Include figure files
\usepackage{dcolumn}% Align table columns on decimal point
\usepackage{bm}% bold math
\usepackage{lineno}% Enable numbering of text and display math
\usepackage[utf8]{inputenc}
\usepackage[T1]{fontenc}
\usepackage{mathptmx}
\usepackage{bm}
\usepackage{etoolbox}
\usepackage{tabularx}
\usepackage{subcaption}
\usepackage{svg}
\usepackage{epstopdf}
\usepackage[justification=raggedright]{caption}
\usepackage{lmodern}
\usepackage{multirow}
\usepackage{textcomp,mathcomp}
\usepackage{booktabs}  % 专业表格线
\usepackage{cellspace} % 单元格间距
\usepackage{array}      % 增强表格功能
\usepackage{makecell}
\usepackage{cancel}
\usepackage{CJKutf8}
\DeclareRobustCommand{\zh}[1]{\begin{CJK}{UTF8}{gbsn}#1\end{CJK}}

\usepackage{hyperref}
\hypersetup{
colorlinks=true,
linkcolor=blue,
anchorcolor=blue,
citecolor=blue}

\makeatletter
\def\@email#1#2{%
 \endgroup
 \patchcmd{\titlejamming@produce}
  {\frontmatter@RRAPformat}
  {\frontmatter@RRAPformat{\produce@RRAP{*#1\href{mailto:#2}{#2}}}\frontmatter@RRAPformat}
  {}{}
}%
\makeatother

\preprint{AIP/123-QED}

\begin{document}

\title{From Graph Laplacian to Ring Polymer Dynamics: Part I}
% Force line breaks with \\

\author{Dingyi Pan \zh{(潘定一)}}
\affiliation{State Key Laboratory of Fluid Power and Mechatronic Systems and Department of Engineering Mechanics, Zhejiang University, Hangzhou 310027, China}
\affiliation{Zhejiang Key Laboratory of Intelligent High Speed UAV Technology, Hangzhou 310027, China}
\affiliation{Innovation Center of Yangtze River Delta, Zhejiang University, Jiaxing 314102, China}

\author{Ting Ye \zh{(叶挺)}}
\thanks{Corresponding author: yeting@jlu.edu.cn}
\affiliation{Department of Computational Mathematics, School of Mathematics, Jilin University, Changchun 130012, China}

\author{Nhan Phan-Thien (Phan Thi\d{\^{e}}n Nh\^{a}n)}
\affiliation{State Key Laboratory of Fluid Power and Mechatronic Systems and Department of Engineering Mechanics, Zhejiang University, Hangzhou 310027, China}
\affiliation{Department of Mechanical Engineering, National University of Singapore, Singapore 117575}
\affiliation{Mekong University (MKU), Vinh Long Province, Vietnam}	

\date{August 2026}% It is always \today, today,

\begin{abstract}
A graph-theoretic formulation of overdamped Langevin dynamics and constitutive equations for ring polymers is developed. The polymer molecule is represented as a bead--spring network whose connectivity is described by a graph Laplacian. Starting from overdamped stochastic equations for Hookean bead--spring systems, the modal dynamics are obtained through diagonalization of the graph Laplacian, thereby establishing a direct connection between polymer topology, relaxation spectra, and viscoelastic constitutive behavior. The trimer ring polymer is first analyzed as the simplest nontrivial closed polymer network. In the symmetric case, the internal deformation subspace is shown to be isotropic, producing degenerate internal modes and a single relaxation time despite the existence of multiple springs. When the symmetry is broken through unequal spring stiffnesses or unequal Stokes frictions, the degeneracy is removed and the constitutive behavior becomes intrinsically multimode. The analysis is then generalized to a ring polymer consisting of an arbitrary number of beads with periodic connectivity. The cyclic graph Laplacian is diagonalized exactly by discrete Fourier modes, leading to explicit modal Langevin equations and closed-form relaxation spectra. The modal configuration tensors are shown to satisfy upper-convected Maxwell-type equations, and the polymer stress is demonstrated to be a multimode upper-convected Maxwell fluid whose relaxation spectrum is determined entirely by the graph-Laplacian eigenvalues. By eliminating the modal stresses, a closed constitutive equation for the total polymer stress is derived, yielding a hierarchy of higher-order upper-convected Maxwell models whose coefficients are elementary symmetric functions of the modal relaxation times. The formulation is further extended to ring polymers with unequal spring stiffnesses and unequal Stokes frictions, resulting in a generalized eigenvalue problem involving weighted graph Laplacians. The present work establishes an explicit topology--spectrum--constitutive correspondence for bead--spring polymer systems and provides a unified framework linking spectral graph theory, stochastic polymer dynamics, and continuum viscoelastic constitutive modeling.
\vspace*{1mm} \\
To cite this paper: 
 Pan, Dingyi, Ye, Ting and Phan-Thien, Nhan. "From graph Laplacian to ring polymer dynamics: part I" Transport Phenomena, vol. 1, no. 3, 2026, pp. 20260089. https://doi.org/10.1515/tp-2026-0089
\end{abstract}

\maketitle

\section{Introduction}
Ring polymers constitute a topologically closed class of macromolecules in which the terminal ends of a polymer chain are permanently joined to form a loop. Unlike linear polymers, ring polymers do not possess free ends, and this topological constraint fundamentally modifies their equilibrium conformations, relaxation spectra, and transport properties. Over the past several decades, ring polymers have attracted substantial attention in polymer physics because of their unusual dynamical behavior in dilute solutions and melts, including anomalous diffusion, reduced entanglement effects, compact conformations, threading phenomena, and unconventional rheological responses. Classical studies of polymer dynamics, beginning with the Rouse model \citep{rouse1953} and later extended by Zimm \citep{zimm1956} and Doi--Edwards \citep{doi1988}, established the central role of bead--spring Langevin descriptions in connecting microscopic molecular motion to macroscopic viscoelastic constitutive behavior. For general polymer networks, the generalized Gaussian structure (GGS) framework relates the relaxation spectrum to the eigenvalues of the connectivity Laplacian \citep{ggs2018,meshlike1998}. The polymer stress in such bead--spring networks is given by the Kramers expression, yielding multimode upper-convected Maxwell or Oldroyd-B constitutive equations \citep{bird1987}. Graph-theoretic approaches using the connectivity matrix have been developed to describe equilibrium configurational statistics and network elasticity for arbitrary polymer topologies, including branched and cross-linked structures \citep{eichinger1972, eichinger1980, graessley1975}. Among these, Wiest et al. \citep{wiest1987} developed a bead–spring kinetic theory for monodisperse rings with equal spring constants and equal bead friction coefficients. By diagonalizing the cyclic graph Laplacian, they obtained Fourier-mode relaxation spectra and derived closed-form expressions for the zero-shear viscosity and first normal-stress coefficient in terms of sums over modal relaxation times. However, their analysis was restricted to the fully symmetric case, and they did not pursue the elimination of modal stresses to obtain a closed constitutive equation for the total stress—a step that is essential for understanding the hierarchical structure of the viscoelastic response.

The present work revisits ring-polymer dynamics from a graph-theoretic (for excellent texts on this, consult Chung \cite{Chung1997} or Spielman \cite{Spielman2019}) and constitutive-mechanics viewpoint. In the bead--spring representation, the connectivity of the polymer molecule naturally defines a graph Laplacian, whose spectral properties determine the internal relaxation modes of the system. For open chains, these modes reduce to the classical Rouse cosine modes. For ring polymers, the periodic topology generates a cyclic graph Laplacian whose eigenvectors are discrete Fourier modes and whose eigenvalues determine the viscoelastic relaxation spectrum. From this perspective, the polymer relaxation spectrum is fundamentally a spectral property of the molecular connectivity graph.

A central objective of this work is to establish an explicit and systematic connection between graph topology, modal Langevin dynamics, and macroscopic constitutive equations. Starting from overdamped Langevin equations for Hookean bead--spring systems, we derive modal equations through diagonalization of the graph Laplacian. The associated configuration tensors are shown to obey upper-convected Maxwell-type evolution equations, leading directly to constitutive equations for the polymer stress. In the symmetric trimer, the internal deformation subspace is isotropic, producing degenerate relaxation modes and a single upper-convected Maxwell constitutive equation despite the presence of multiple springs. When this symmetry is broken by unequal spring stiffnesses or unequal Stokes frictions, the degeneracy is removed and the constitutive equation becomes multimode.

The analysis is then generalized to a ring polymer consisting of an arbitrary number of beads with periodic connectivity. The cyclic Laplacian is diagonalized exactly by discrete Fourier modes, yielding explicit modal relaxation spectra. The resulting polymer stress is shown to be a multimode upper-convected Maxwell fluid whose relaxation times are determined entirely by the eigenvalues of the cyclic graph Laplacian. Furthermore, by eliminating the modal stresses, a closed constitutive equation for the total polymer stress is derived. This equation takes the form of a higher-order upper-convected Maxwell model, whose coefficients are elementary symmetric functions of the modal relaxation times. In this manner, the constitutive structure emerges directly from the spectral structure of the underlying polymer connectivity graph. 

The formulation is further extended to the case of unequal Stokes frictions and unequal spring stiffnesses. In this more general setting, the dynamics are governed by a generalized eigenvalue problem involving the weighted graph Laplacian and the friction tensor. The resulting relaxation spectrum remains strictly positive apart from the translational mode, reflecting the positive-semidefinite structure of the spring energy and the positive-definite nature of the friction tensor. The spring-connectivity matrix appearing in the bead--spring dynamics is precisely the graph Laplacian associated with the polymer connectivity network. The spectral properties of graph Laplacians are well studied in spectral graph theory \cite{Chung1997,Spielman2019} and provide the natural and unified framework linking molecular topology, spectral graph structure, and viscoelastic constitutive behavior.

The present work is therefore not intended as a new theory of ring-polymer dynamics per se, but rather as a unified constitutive formulation of ring-polymer Langevin dynamics based on graph spectral structure. The results show explicitly how polymer topology determines relaxation spectra and how those spectra generate hierarchical upper-convected constitutive equations. This viewpoint provides a compact and transparent connection between microscopic bead--spring dynamics and macroscopic rheological response. Within this framework, the model is restricted to free-draining Hookean rings and does not include excluded-volume, hydrodynamic, or entanglement effects; the relaxation spectrum is therefore determined by the weighted graph Laplacian together with the bead-friction metric. For supplementary reading, a graduate set of lecture notes on Langevin analysis of microstructured fluids is available \citep{npt2026}.

\section{Trimer Model for Ring Polymer}
\begin{figure}[htb]
    \centering
    \includegraphics[width=0.6\linewidth]{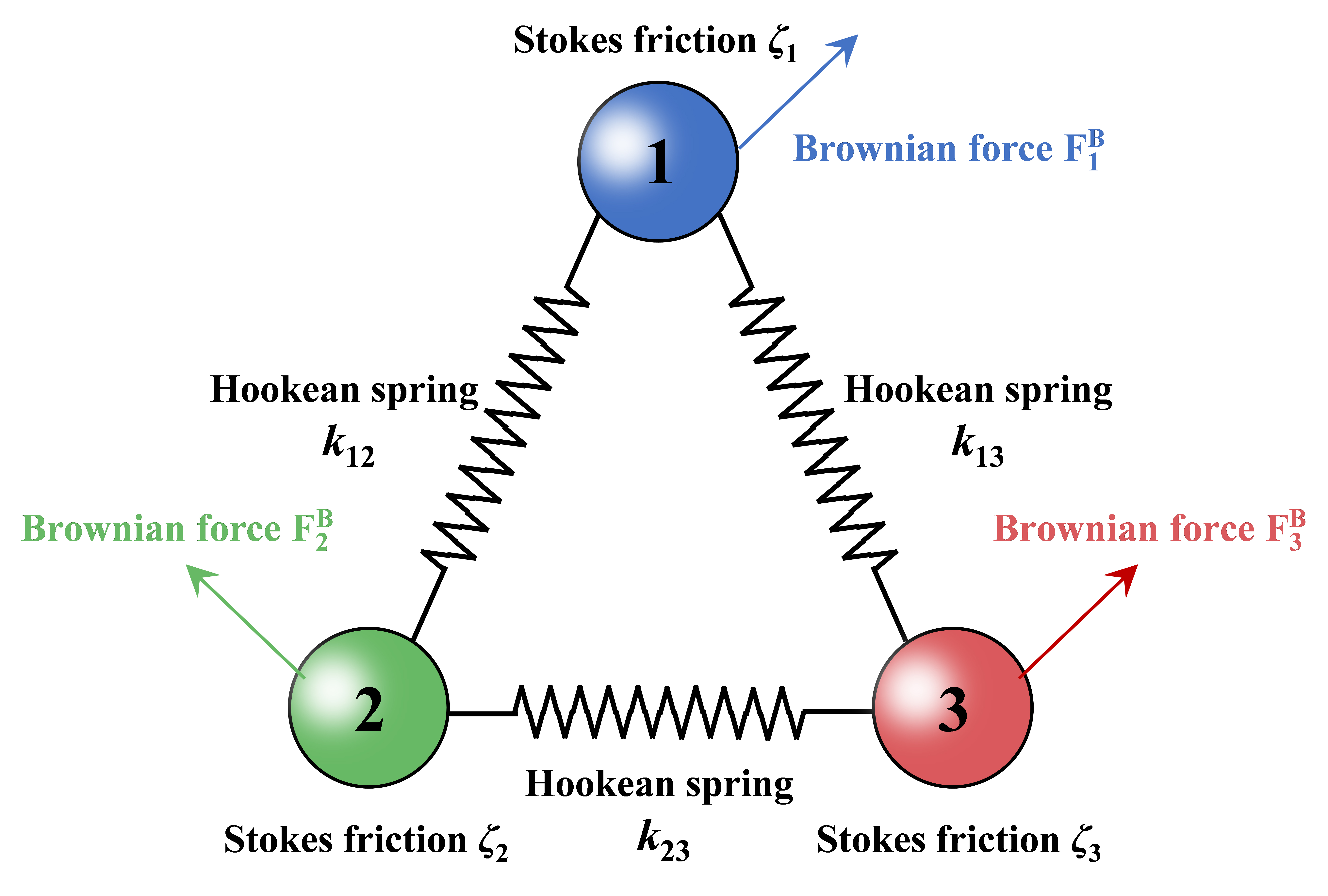}
    \caption{A trimer model for a ring polymer. The connectivity of the system, or its graph Laplacian, is reflected by the connector springs between the beads.}
    \label{fig1}
\end{figure}

We start with a polymer trimer consisting of three beads connected in a closed triangular topology, Fig.~\ref{fig1}. This is the simplest nontrivial ring-polymer model, where the connectivity of the beads is represented as
\[
1 \leftrightarrow 2,
\qquad
2 \leftrightarrow 3,
\qquad
3 \leftrightarrow 1.
\]
This connectivity is reflected in the diagram with the springs. Each bead experiences Stokes drag and Brownian forcing, while adjacent bead pairs are connected by entropic Hookean springs. Their position vectors are represented by $
\mathbf r_1,~\mathbf r_2$, and $\mathbf r_3$.

%%%%%%%%%%%%%%%%%%%%%%%%%%%%%%%%%%%%%%%%%%%%%%%%%%%%%%%%%%%%

\subsection{Symmetric Overdamped Trimer}
It is pedagogical to first consider a symmetric overdamped case where the bead Stokes frictions are identical, $\zeta_1=\zeta_2=\zeta_3=\zeta$,
the spring constants are identical and positive, $k_{12}=k_{23}=k_{31}=k$,
where $k_{ij}$ is the spring stiffness between bead $i$ and bead $j$, and the dynamics are overdamped, i.e., inertial terms are neglected in the overdamped limit.

The spring potential energy is
\[
U=
\frac{k}{2}
\left(
|\mathbf r_1-\mathbf r_2|^2
+
|\mathbf r_2-\mathbf r_3|^2
+
|\mathbf r_3-\mathbf r_1|^2
\right),
\]
and the overdamped Langevin equations are
\begin{align}
\zeta(\dot{\mathbf r}_1-\mathbf u_1)
&=
-k(2\mathbf r_1-\mathbf r_2-\mathbf r_3)
+\mathbf F_1^B, \label{1}
\\
\zeta(\dot{\mathbf r}_2-\mathbf u_2)
&=
-k(2\mathbf r_2-\mathbf r_3-\mathbf r_1)
+\mathbf F_2^B,
\\
\zeta(\dot{\mathbf r}_3-\mathbf u_3)
&=
-k(2\mathbf r_3-\mathbf r_1-\mathbf r_2)
+\mathbf F_3^B, \label{3}
\end{align}
or simply
\begin{equation}
    \zeta \left(\dot{\bf R} - {\bf U} \right) = -k{ L}_s {\bf R} + {\bf F}^{B}, \label{4}
\end{equation}
where $\mathbf R = (\mathbf r_1, \mathbf r_2, \mathbf r_3)^T $, 
$\mathbf U = (\mathbf u_1, \mathbf u_2, \mathbf u_3)^T $, 
and $\mathbf F^B = (\mathbf F^B_1, \mathbf F^B_2, \mathbf F^B_3)^T $ 
are block or column vectors whose entries are spatial vectors, and 
$L_s$ is the {\it spring connectivity matrix} for the trimer model Eq.~(\ref{4}), also called its {\it graph Laplacian},
\begin{equation}
L_s=
\begin{pmatrix}
2 & -1 & -1
\\
-1 & 2 & -1
\\
-1 & -1 & 2
\end{pmatrix}. \label{5}
\end{equation}
In this formulation, the system dynamics can be recast in terms of a graph Laplacian \citep{Chung1997}, symbolically $\boldsymbol{\zeta} \dot {\bf r} = -k{\cal L}_s{\bf r} +{\bf F}^B $, where $\boldsymbol{\zeta}$ is the friction metric, ${\cal L}_s$ is the graph Laplacian, and ${\bf F}^B$ is the external (Brownian) force. Defining the connector vectors as $\mathbf Q_{ij} = \mathbf r_j - \mathbf r_i$, we note that these vectors are not independent because of the loop topological constraint: 
\begin{equation}
	{\bf Q}_{12} + {\bf Q}_{23} + {\bf Q}_{31} = {\bf 0}.
\end{equation} This identity does not make the three bead-position equations redundant; the bead dynamics still include the independent translational mode.

%%%%%%%%%%%%%%%%%%%%%%%%%%%%%%%%%%%%%%%%%%%%%%%%%%%%%%%%%%%%

\subsubsection{Normal Modes}
The aim of the normal mode transformation is to diagonalize this graph Laplacian, ${ L}_s{\bf v}_s = \mu_s{\bf v}_s$. 
The eigenvalues of ${ L}_s$ are
\[
\mu_0=0,
\qquad
\mu_1=\mu_2=3.
\]
The fact that $\mu_0 =0$ is an eigenvalue is easily seen, as the sum of every row of the Laplacian matrix is zero, thus 
\begin{equation*}
    { L}_s 
    \begin{pmatrix}
    1\\1\\1    
    \end{pmatrix} = 0,
\end{equation*}
therefore ${\bf v}_s^{(0)} = (1,1,1)$ is the eigenvector corresponding to eigenvalue $\mu_0 = 0$. This mode is, in fact, the translational mode of the trimer center of mass. The other two eigenvectors lie in the subspace orthogonal to $\mathbf{v}_s^{(0)}$. We choose $\mathbf{v}_s^{(1)} = (1,-1,0)$ and $\mathbf{v}_s^{(2)} = (1,1,-2)$, which satisfy $\mathbf{v}_s^{(1)} \perp \mathbf{v}_s^{(0)}$ and $\mathbf{v}_s^{(2)} \perp \{\mathbf{v}_s^{(0)}, \mathbf{v}_s^{(1)}\}$. These are then scaled to unit norm. Thus, the orthonormal transformation can be chosen as, (note ${ TT}^T ={ T^T  T}={\bf I}$)
\begin{equation}
    {T} =
    \begin{pmatrix}
        1/\sqrt{3} & 1/\sqrt{3} & 1/\sqrt{3} \\
        1/\sqrt{2} & -1/\sqrt{2} & 0 \\
        1/\sqrt{6} & 1/\sqrt{6} & -2/\sqrt{6}
    \end{pmatrix}
    \label{7}
\end{equation}
It can be verified that ${ TL}_s{ T}^T =\text{diag} (0,3,3),$ as it must, corresponding to a zero eigenvalue and two degenerate eigenvalues of 3. The normal mode transformation, $({\bf X}_0, {\bf X}_1, {\bf X}_2)^T   = { T} ({\bf r}_1, {\bf r}_2, {\bf r}_3)^T  $, or, $ ({\bf r}_1, {\bf r}_2, {\bf r}_3)^T   =T^T  ({\bf X}_0, {\bf X}_1, {\bf X}_2)^T   $:
\begin{align}
\mathbf X_0
= \frac{1}{\sqrt3}
(\mathbf r_1+\mathbf r_2+\mathbf r_3)&,\quad {\bf r}_1 =\frac{1}{\sqrt{3}}{\bf X}_0+\frac{1}{\sqrt{2}}{\bf X}_1+\frac{1}{\sqrt{6}}{\bf X}_2
\\
\mathbf X_1
= \frac{1}{\sqrt2}
(\mathbf r_1-\mathbf r_2)&,\quad {\bf r}_2 = \frac{1}{\sqrt{3}}{\bf X}_0 - \frac{1}{\sqrt{2}}{\bf X}_1+\frac{1}{\sqrt{6}}{\bf X}_2
\\
\mathbf X_2
= \frac{1}{\sqrt6}
(\mathbf r_1+\mathbf r_2-2\mathbf r_3) &,\quad {\bf r}_3 = \frac{1}{\sqrt{3}}{\bf X}_0 - \frac{2}{\sqrt{6}}{\bf X}_2
\end{align}
converts the Langevin equations Eq.~(\ref{4}) to their modal equations:
\begin{align}
\dot{\mathbf X}_0
&=
\mathbf U_0
+
\frac{1}{\zeta} {\mathbf \Xi}_0,
\label{11} \\
\dot{\mathbf X}_1
&=
\mathbf L\cdot\mathbf X_1
-\frac{3k}{\zeta}\mathbf X_1
+
\frac{1}{\zeta} {\mathbf \Xi}_1, \label{12}
\\
\dot{\mathbf X}_2
&=
\mathbf L\cdot\mathbf X_2
-\frac{3k}{\zeta}\mathbf X_2
+
\frac{1}{\zeta} {\mathbf \Xi}_2, \label{13}
\end{align}
where the solvent velocity is written as ${\bf u} ({\bf x}) = {\bf Lx}$, with $\mathbf L$ the velocity gradient tensor defined componentwise by $L_{ij} = \partial u_i / \partial x_j$, and $ {\mathbf \Xi}_j$ is the Brownian forces in normal mode coordinates, ${\mathbf \Xi} = {\bf TF}^B$,
\begin{align*}
    {\mathbf \Xi}_0 &= \frac{1}{\sqrt{3}}\left ( {\bf F}^B_1 +  {\bf F}^B_2 +  {\bf F}^B_3  \right) \\
    {\mathbf \Xi}_1 &= \frac{1}{\sqrt{2}}\left ( {\bf F}^B_1 -  {\bf F}^B_2  \right) \\
    {\mathbf \Xi}_2 &= \frac{1}{\sqrt{6}}\left ( {\bf F}^B_1 +  {\bf F}^B_2 - 2 {\bf F}^B_3  \right) 
\end{align*}
This choice of normal mode transformation preserves kinetic energy, $ \dot{\bf r}_i \cdot \dot{\bf r}_i= \dot{\bf X}_i\cdot \dot{\bf X}_i$, and the independence of the transformed Brownian forces, due to the orthogonality of the transformation ${T}$,
\begin{equation}
    \langle {\mathbf \Xi}_p(t){\mathbf \Xi}_q(t')\rangle = 2k_BT\zeta \delta_{pq}{\bf I} \delta (t-t'). \label{14}
\end{equation}  
Returning to the modal dynamics (\ref{11}-\ref{13}), it is seen that the relaxation times of the two non-trivial {\it internal} modes ${\bf X}_1$ and ${\bf X}_2$ are identical,
\[
\lambda=\frac{\zeta}{3k},
\]
coming from the internal symmetry under rotations/permutations of the three beads.
%%%%%%%%%%%%%%%%%%%%%%%%%%%%%%%%%%%%%%%%%%%%%%%%%%%%%%%%%%%%

\subsubsection{Constitutive Equation for the Symmetric Trimer}

Define
\begin{equation}
\mathbf A_\alpha
=
\langle
\mathbf X_\alpha\mathbf X_\alpha
\rangle,
\qquad
\alpha=1,2 ~\text{(no sum)}.
\end{equation}
Then, from the modal equations (\ref{12}-\ref{13}), we find that $\dot{\bf A}_\alpha=\langle \dot{\bf X}_\alpha {\bf X}_\alpha + {\bf X}_\alpha \dot{\bf X}_\alpha \rangle$, and these terms contain quadratic Brownian terms that contribute to $2k_BT/\zeta {\bf I}$, from the statistics of $ {\mathbf \Xi}_p$, (\ref{14}). This leads to
\[
\frac{d\mathbf A_\alpha}{dt}
=
\mathbf L\cdot\mathbf A_\alpha
+
\mathbf A_\alpha\cdot\mathbf L^T  
-
\frac{6k}{\zeta}\mathbf A_\alpha
+
\frac{2k_BT}{\zeta}\mathbf I.
\]
Note that the relaxation time for the modal configuration tensor is precisely half that of the internal modes (this is also the relaxation time for the polymer stress, refer to (\ref{17}) and (\ref{22}) below). Introduce the {\it upper-convected derivative}, for any second-order tensor $\bf A$,
\begin{equation}
\frac{\delta}{\delta t}{\mathbf A}
=
\frac{d\mathbf A}{dt}
-
\mathbf L\cdot\mathbf A
-
\mathbf A\cdot\mathbf L^T  , \label{UCD}
\end{equation}
then the two modal configuration tensors obey the same upper-convected Maxwell (UCM) model:  
\begin{equation}
\frac{\delta}{\delta t}{\mathbf A}_\alpha
+
\frac{6k}{\zeta}\mathbf A_\alpha
=
\frac{2k_BT}{\zeta}\mathbf I. \label{17}
\end{equation}
From the modal transformation, it can be verified that 
\begin{align}
    {\bf Q}_{12} &= {\bf r}_2 - {\bf r}_1 = -\sqrt{2}{\bf X}_1, \\ 
    {\bf Q}_{23} &= {\bf r}_3 - {\bf r}_2 = \frac{1}{\sqrt{2}}{\bf X}_1-\frac{3}{\sqrt{6}}{\bf X}_2,
    \\
    {\bf Q}_{31}&= {\bf r}_1 - {\bf r}_3 = \frac{1}{\sqrt{2}}{\bf X}_1+\frac{3}{\sqrt{6}}{\bf X}_2,  
\end{align}
leading to the raw polymer stress ($\nu$ is the trimer number density)
\begin{align}
\boldsymbol{S}
&= \nu k
\left< \mathbf Q_{12}\mathbf Q_{12} + \mathbf Q_{23}\mathbf Q_{23} + \mathbf Q_{31}\mathbf Q_{31} \right>, \nonumber \\
&= 3\nu k
(\mathbf A_1+\mathbf A_2).
\end{align}
As ${\bf A}_\alpha, \alpha = 1,2$ obey the constitutive equation (\ref{17}), the constitutive equation for the stress $\boldsymbol{S}$ is also a UCM equation. We further define the polymer extra stress as the spring stress minus its equilibrium isotropic part,
\begin{equation*}
	\boldsymbol{\tau} = \boldsymbol{S} - 2\nu k_B T\,\mathbf I,
\end{equation*}
so that $\boldsymbol{\tau}$ vanishes at equilibrium. With this definition and using $\frac{\delta}{\delta t}\mathbf I = -2\mathbf D$ where $\mathbf{D} = \frac{1}{2}(\mathbf{L} + \mathbf{L}^T)$,
equation~(\ref{17}) leads to the familiar UCM form
\begin{equation}
\lambda
\frac{\delta}{\delta t}{\boldsymbol\tau}
+
\boldsymbol\tau
=
2\eta\mathbf D,
\label{22}
\end{equation}
with relaxation time and polymer viscosity given by
\begin{equation}
\lambda=\frac{\zeta}{6k},
\qquad
\eta
=
2\nu k_BT\lambda
=
\frac{\nu k_BT\zeta}{3k}.
\end{equation}

%%%%%%%%%%%%%%%%%%%%%%%%%%%%%%%%%%%%%%%%%%%%%%%%%%%%%%%%%%%%

\subsubsection{Why Only One Relaxation Time?}

\begin{figure}[htbp]
\centering
\includegraphics[width=0.6\textwidth]{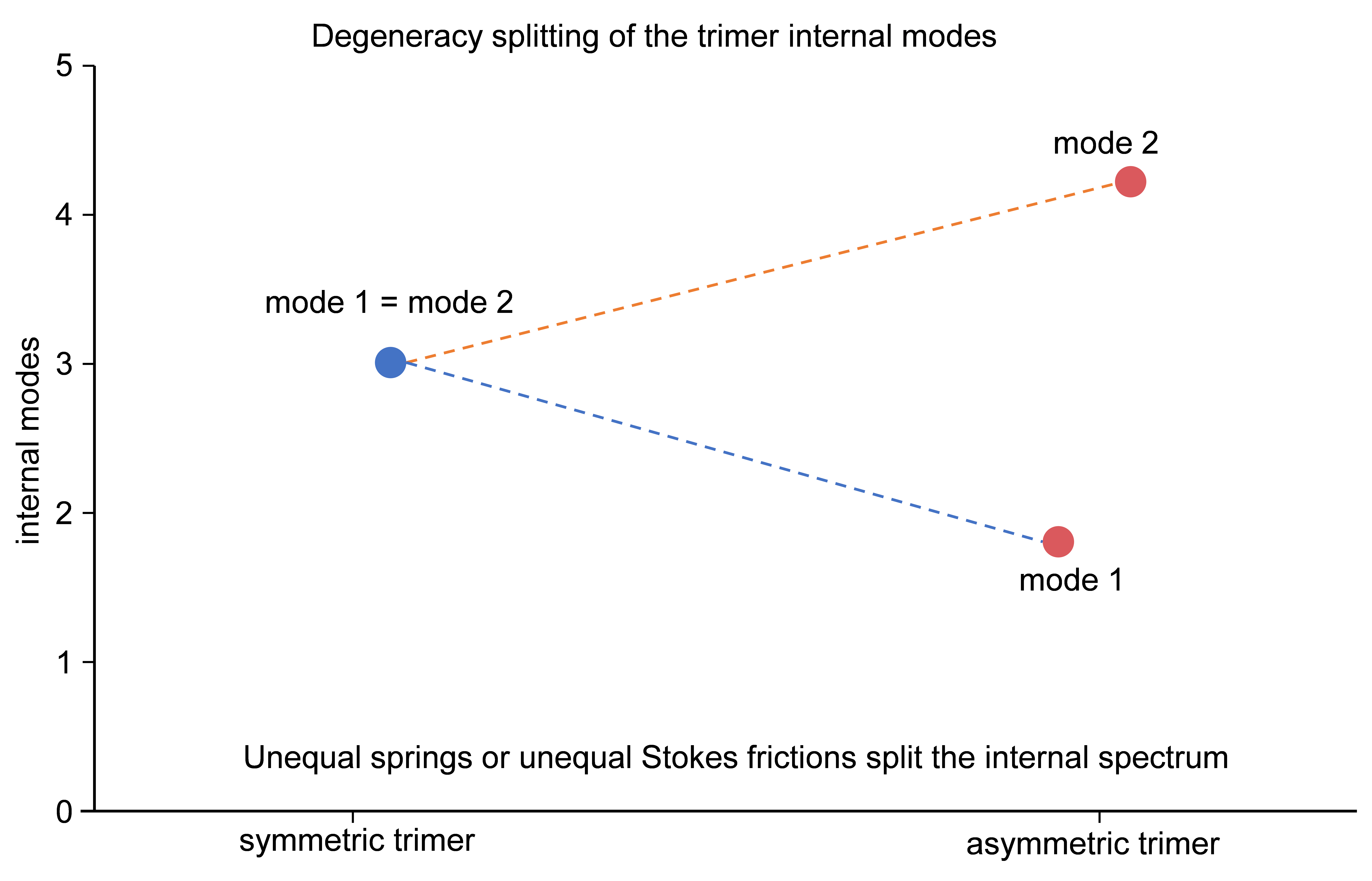}
\caption{
	Schematic illustration of the degeneracy splitting of the two internal modes of the trimer. In the symmetric trimer, the two internal modes are degenerate, yielding a single relaxation rate. Breaking the symmetry by unequal spring constants or unequal Stokes frictions lifts the degeneracy, producing two distinct relaxation rates and hence a two-mode upper-convected Maxwell model.
}
\label{fig:trimer-splitting}
\end{figure}

The system possesses three normal modes:
\begin{itemize}
\item one translational mode, $\mu_0=0$,
\item two internal deformation modes, $\mu_1=\mu_2=3$.
\end{itemize}
The translational mode does not stretch springs and therefore contributes no stress. 
The two internal modes are degenerate, because the triangular connectivity is invariant under bead permutations. Thus, the stress contains two contributing modes with identical decay rates, obeying the same constitutive equation, and possesses a single relaxation time. A deeper reason is the isotropy of the degenerate internal sub-space.
Once this symmetry is perturbed, by either unequal springs, or unequal Stokes frictions, or hydrodynamic interactions, the isotropy of the internal subspace disappears, and the constitutive equation then becomes two-mode. The splitting of the degenerate internal spectrum under symmetry breaking is illustrated schematically in Fig.~\ref{fig:trimer-splitting}, illustrating how this degeneracy is lifted when the equality of spring constants or Stokes frictions is broken. 
Compared to a dumbbell with the same Stokes drag and spring stiffness, whose relaxation time is $\zeta/4k$, the symmetric trimer has a relaxation time that is $2/3$ of the dumbbell's value,
\begin{equation}
    \frac{\lambda^{trimer}}{\lambda^{dumbbell}}= \frac 23.
\end{equation}
The trimer can be opened up at one vertex into a three-bead Rouse chain; this Rouse chain has two relaxation modes, a fast mode of relaxation time $\zeta/6k$, and a slower mode of relaxation time $\zeta/2k$. On the basis of comparing the longest relaxation modes, 
\begin{equation}
    \frac{\lambda^{trimer}}{\lambda^{Rouse}}= \frac 13.
\end{equation}
Physically, the symmetric trimer is more constrained because each bead is connected to two springs, while the dumbbell and open Rouse chain have free-end softness, and consequently can sample a broader set of configurations and relax slower than the trimer.

%%%%%%%%%%%%%%%%%%%%%%%%%%%%%%%%%%%%%%%%%%%%%%%%%%%%%%%%%%%%
\subsection{General Trimer Model for Polymer Ring}
Now consider the more general case in which the spring stiffnesses are $k_{12}=a$, $k_{23}=b$, $k_{31}=c$, and the bead frictions are $\zeta_1$, $\zeta_2$, $\zeta_3$ (not necessarily equal).

Define the Stokes friction tensor by
\[
\bm{\Gamma}
=
\mathrm{diag}(\zeta_1,\zeta_2,\zeta_3).
\]
Since all the Stokes frictions are necessarily positive, $\bm{\Gamma}$ is positive definite, $\mathbf {v}^T   \mathbf{\Gamma v}>0$, for all non-zero vectors $\bf v$. Now, 
the spring energy of the system becomes
\[
U=
\frac12 a|\mathbf r_1-\mathbf r_2|^2
+
\frac12 b|\mathbf r_2-\mathbf r_3|^2
+
\frac12 c|\mathbf r_3-\mathbf r_1|^2,
\]
which produces the spring stiffness matrix
\[
\mathbf A=
\begin{pmatrix}
a+c & -a & -c
\\
-a & a+b & -b
\\
-c & -b & b+c
\end{pmatrix}.
\]
This matrix is positive semidefinite, $\mathbf{v}^T  \mathbf{Av} \geq 0$. 
The overdamped Langevin equations for the system
\begin{equation}
    \bm{\Gamma}
    (\dot{\mathbf r}-\mathbf L\mathbf r)
    = -\mathbf A\mathbf r + \mathbf F^B.
\label{26}
\end{equation}
The graph Laplacian structure of (\ref{26}) is clearly seen. To transform the system into its modal form, we need to solve the generalized eigenproblem
\begin{equation}
    \mathbf A\mathbf v_p = \mu_p \bm{\Gamma}\mathbf v_p.
\end{equation}
Since the sum of any column (or row) of the stiffness matrix is zero, one eigenvalue is always zero:
\[
\mu_0=0.
\]
corresponding to the translational mode of the system. 
The two nonzero eigenvalues satisfy the following eigenvalue problem (re-writing $\mu_i$ as $\mu$)
\begin{equation}
\mu^2\zeta_1\zeta_2\zeta_3
-
\mu
\left[
a\zeta_3(\zeta_1+\zeta_2)
+
b\zeta_1(\zeta_2+\zeta_3)
+
c\zeta_2(\zeta_1+\zeta_3)
\right] +
(ab+bc+ca)
(\zeta_1+\zeta_2+\zeta_3)
=0.
\end{equation}
These two eigenvalues are necessarily positive, by the positive definiteness of $\bm{\Gamma}$ and the positive semidefiniteness of $\bf A$ ($\mu = {\mathbf{v}^T\mathbf{Av}}/{\mathbf{v}^T\mathbf{\Gamma v}}$).

The relaxation times for the two modes are
\begin{equation}
\lambda_p=\frac{1}{2\mu_p},
\qquad
p=1,2.    
\end{equation}
For the general trimer case, the total polymer stress is
\begin{equation}
\boldsymbol\tau
=
\boldsymbol\tau_1+\boldsymbol\tau_2,    
\label{30}
\end{equation}
each polymer mode satisfies a UCM model,
\begin{equation}
\lambda_p
\frac{\delta}{\delta t} {\boldsymbol\tau}_p
+
\boldsymbol\tau_p
=
2\eta_p\mathbf D,
\label{31}
\end{equation}
where
\begin{equation}
\eta_p
=
\frac{\nu k_BT}{2\mu_p}. 
\end{equation}
From (\ref{30} - \ref{31}), a constitutive equation for the polymer stress can be derived
\begin{equation}
    \boldsymbol{\tau} +(\lambda_1+\lambda_2)\frac {\delta}{\delta t}\boldsymbol{\tau} + \lambda_1\lambda_2\frac{\delta^2}{\delta t^2}\boldsymbol{\tau}=2(\eta_1+\eta_2){\bf D}+2(\eta_1\lambda_2 + \eta_2\lambda_1)\frac{\delta}{\delta t}{\bf D} ,
\label{33}
\end{equation}
where $\frac{\delta}{\delta t}$ is the upper-convected derivative defined in (\ref{UCD}), and, for any second-order tensor $\bf A$, the upper-convected higher-order derivative operator is defined as 
\begin{equation}
    \frac{\delta^2}{\delta t^2} {\bf A}=\frac{\delta}{\delta t}\left ( \frac{\delta}{\delta t} {\bf A}  \right), \quad
    \frac{\delta^{1+m}}{\delta t^{1+m}} {\bf A}=\frac{\delta}{\delta t}\left ( \frac{\delta^m}{\delta t^m} {\bf A}  \right),\quad \mathrm{ integer~ } m \geq 1. 
    \label{UCA}
\end{equation}
The repeated upper-convected derivatives appearing in higher-order constitutive equations should be interpreted recursively rather than as ordinary powers of a linear differential operator. Unlike ordinary time derivatives, the upper-convected derivative contains nonlinear convective terms involving the velocity gradient tensor. Consequently, the upper-convected derivative does not generally commute with tensor multiplication or other nonlinear operations. However, for a prescribed (i.e., independent of the polymer stress) velocity field $\mathbf{u}$, the upper-convected derivative \(\delta/\delta t\) is a linear operator acting on the tensor to which it is applied. The convective term \(\mathbf u \cdot \nabla (\cdot)\) is linear in its argument and does not introduce any nonlinearity in the stress tensor.

%%%%%%%%%%%%%%%%%%%%%%%%%%%%%%%%%%%%%%%%%%%%%%%%%%%%%%%%%%%%

\section{Polymer Ring Model}
\begin{figure}[htb]
    \centering
    \includegraphics[width=0.6\linewidth]{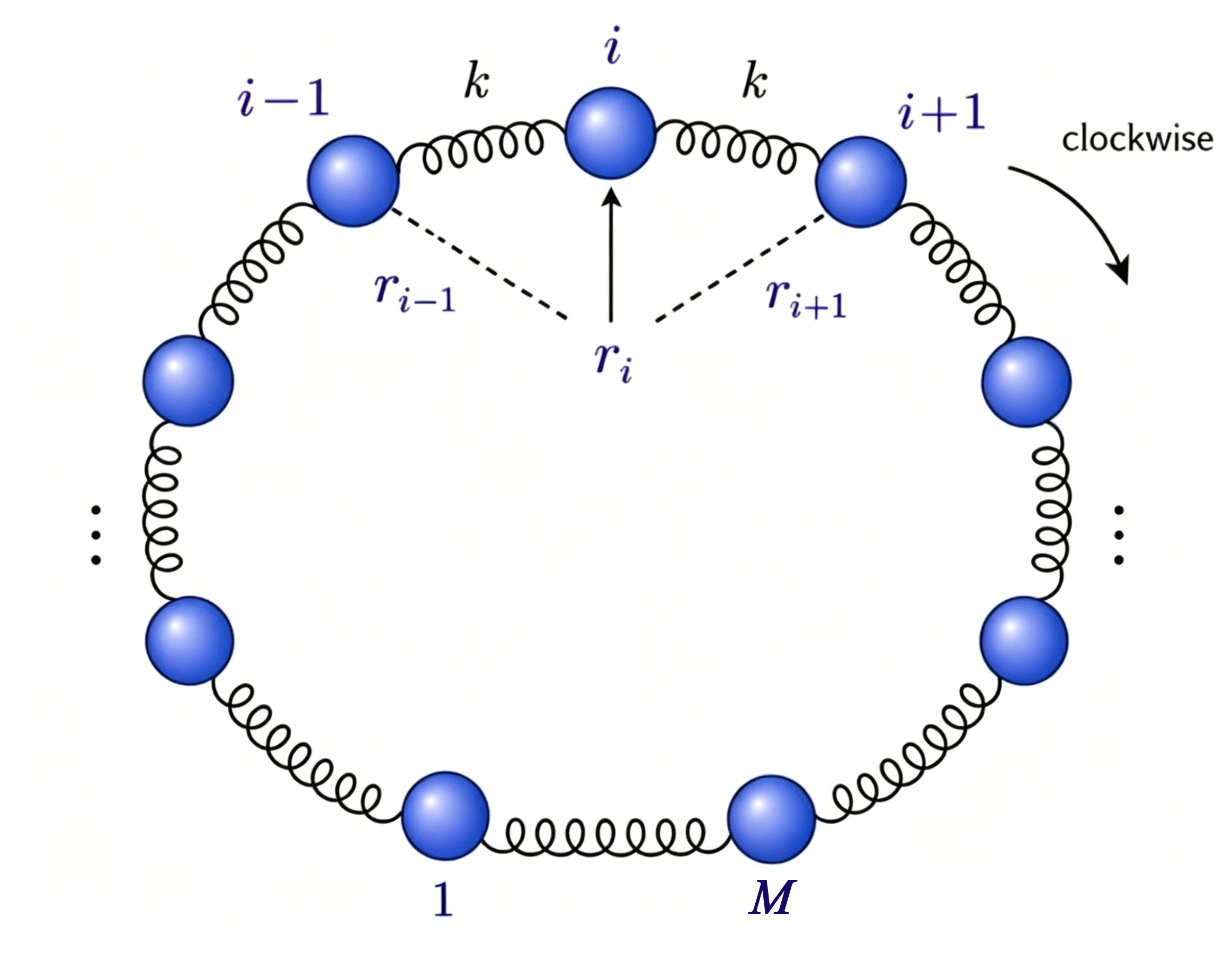}
    \caption{A ring model for a polymer molecule having $M$ $(\geq 3)$ beads and periodic connectivity. Bead $i$ is connected to bead $i-1$ (counterclockwise) and to bead $i+1$ (clockwise) by Hookean springs. Going clockwise the bead indexing increases, $1, 2,3,\ldots,i-1, i, i+1, \ldots, M, 1$. The connectivity of the system, or its graph Laplacian, is reflected by the physical connectivity between the beads.}
    \label{fig2}
\end{figure}
\subsection{Symmetric Ring Model}
We now consider a more general ring chain model consisting of $M$ beads, with bead connectivity represented by
\[
1 \leftrightarrow 2,
\quad
2 \leftrightarrow 3,
\ldots,
i-1 \leftrightarrow i,
\quad
i \leftrightarrow i+1,
~ \ldots , ~ 
M-1 \leftrightarrow M,
\quad
M \leftrightarrow 1,
\]
refer to Fig.~\ref{fig2}.
We start by assuming identical friction \(\zeta\) and Hookean spring stiffness \(k\). These assumptions will be relaxed later.

The overdamped equations are
\begin{equation}
    \zeta(\dot{\mathbf r}_i-\mathbf u_i)
=
-k(2\mathbf r_i-\mathbf r_{i-1}-\mathbf r_{i+1})
+\mathbf F_i^B, \label{35}
\end{equation}
with periodic indexing by definition
\begin{equation}
    \mathbf r_0\equiv \mathbf r_M,
\qquad
\mathbf r_{M+1}\equiv \mathbf r_1, \label{36}
\end{equation}
and 
\begin{equation}
\left<
\mathbf F_p^B(t)\mathbf F_q^B(t')
\right> 
=
2k_BT\zeta
\,
\delta_{pq}
\mathbf I
\delta(t-t'). \label{37}
\end{equation}
These can be written in vector form, or its graph Laplacian,
\begin{equation}
    \zeta(\dot{\mathbf r}-\mathbf u)
=
-k L_R \mathbf r+\mathbf F^B ,\label{38}
\end{equation}
where
\begin{equation}
    L_R=
\begin{pmatrix}
2 & -1 & 0 & \cdots & 0 & -1\\
-1 & 2 & -1 & \cdots & 0 & 0\\
0 & -1 & 2 & \cdots & 0 & 0\\
\vdots & \vdots & \vdots & \ddots & \vdots & \vdots\\
0 & 0 & 0 & \cdots & 2 & -1\\
-1 & 0 & 0 & \cdots & -1 & 2
\end{pmatrix}. \label{39}
\end{equation}
This matrix is the cyclic graph Laplacian of the ring polymer.
The cyclic Laplacian matrix therefore plays the role of a discrete elastic operator for the ring polymer network, in direct analogy with stiffness operators in continuum mechanics.

\subsubsection{Eigenvectors of the Ring graph Laplacian}
Because \(L_R\) is circulant (invariant under cyclic rotations/permutations), its eigenvectors are discrete Fourier modes.
To see this, we define (here, $i$ is the imaginary unit) 
\begin{equation}
\omega_p
=
\exp\left(
\frac{2\pi i p}{M}
\right),
\qquad
p=0,1,\ldots,M-1 .\label{40}
\end{equation}
and choose the normalized vector (later to be seen as eigenvector)
\begin{equation}
\mathbf v_p
=
\frac1{\sqrt M}
\begin{pmatrix}
\omega_p^1\\
\omega_p^2\\
\vdots\\
\omega_p^M
\end{pmatrix}.\label{41}
\end{equation}
To see that this is an eigenvector, we apply \(L_R\) to \(\mathbf v_p\). The resulting \(j\)-th component is
\begin{equation}
(L_R\mathbf v_p)_j
=
2(v_p)_j-(v_p)_{j-1}-(v_p)_{j+1}.
\label{42}
\end{equation}
However, since
$$
(v_p)_j
=
\frac1{\sqrt M}\omega_p^j,
$$
we have
\[
(v_p)_{j-1}
=
\omega_p^{-1}(v_p)_j,
\]
and
\[
(v_p)_{j+1}
=
\omega_p(v_p)_j.
\]
Hence
\begin{equation}
(L_R\mathbf v_p)_j
=
\left(
2-\omega_p-\omega_p^{-1}
\right)
(v_p)_j.
\label{43}
\end{equation}
Therefore
\begin{equation}
L_R\mathbf v_p
=
\mu_p\mathbf v_p, \label{44}
\end{equation}
with eigenvalue
\begin{equation}
\mu_p
=
2-\omega_p-\omega_p^{-1}.
\end{equation}
Noting that
\[
\omega_p+\omega_p^{-1}
=
2\cos\left(
\frac{2\pi p}{M}
\right),
\]
we obtain
\begin{equation}
\mu_p
=
2-2\cos\left(
\frac{2\pi p}{M}
\right)
=
4\sin^2\left(
\frac{\pi p}{M}
\right).
\label{46}
\end{equation}
\begin{figure}[htbp]
\centering
\includegraphics[width=0.8\textwidth]{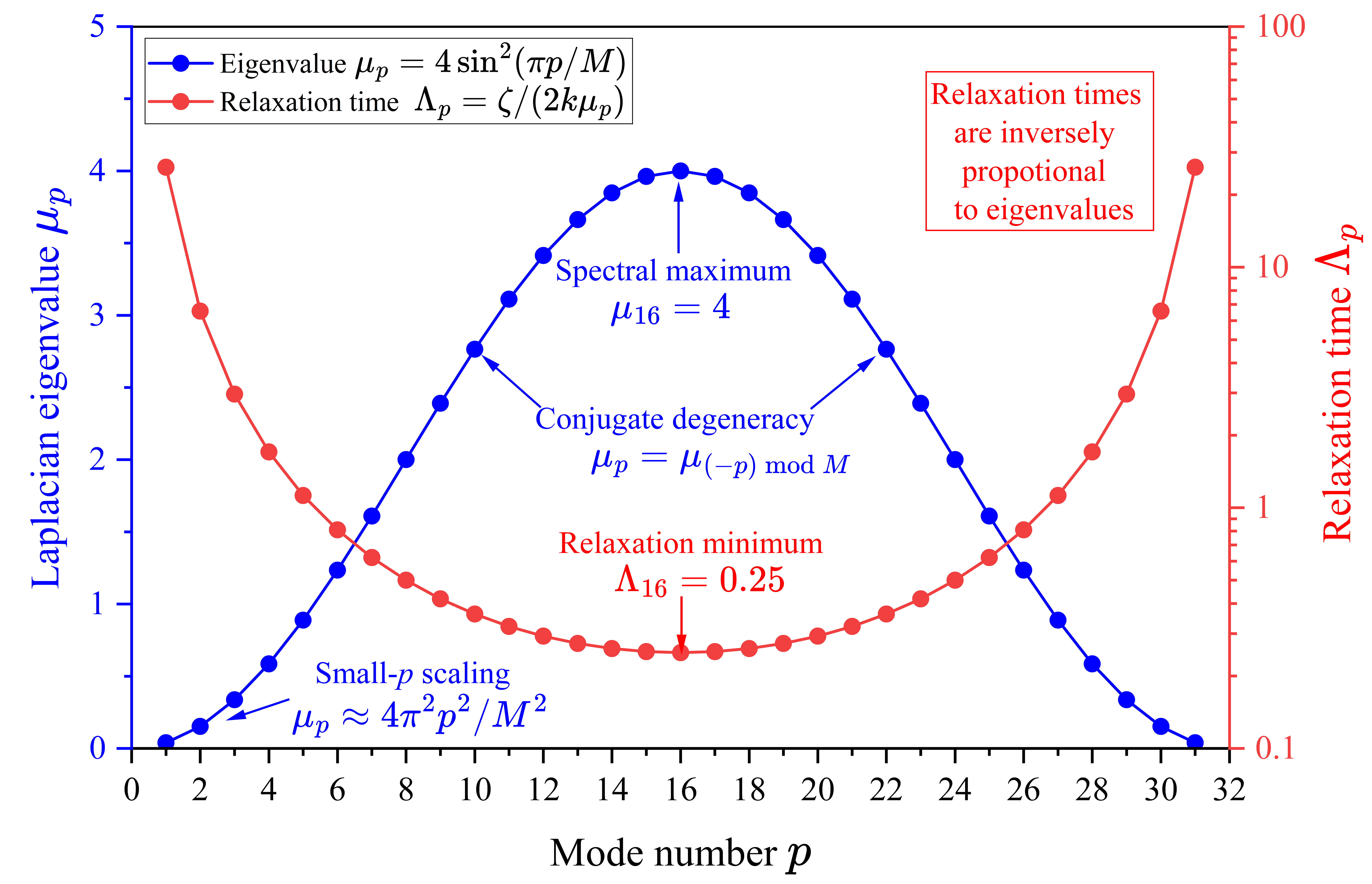}
\caption{Spectrum of the cyclic graph Laplacian for a ring polymer with $M=32$ beads. The eigenvalues are $\mu_p=4\sin^2(\pi p/M)$, showing the conjugate degeneracy $\mu_p= \mu_{(-p) \bmod M}$ and the low-mode scaling $\mu_p\sim 4\pi^2p^2/M^2$. The viscoelastic relaxation times are inversely proportional to these eigenvalues with $\zeta/(2k) = 1$, shown on the secondary vertical axis.}
\label{fig:ring-spectrum}
\end{figure}
The cyclic graph-Laplacian spectrum is shown in Fig.~\ref{fig:ring-spectrum}, illustrating both the conjugate degeneracy and the low-mode quadratic scaling.

%%%%%%%%%%%%%%%%%%%%%%%%%%%%%%%%%%%%%%%%%%%%%%%%%%%%%%%%%%%%

\subsubsection{Modal Coordinates}
Because of the connection (\ref{44}), the modal coordinates are seen to be the projections of ${\bf r}_j$ onto the Fourier eigenvectors:
\begin{equation}
\mathbf X_p
=
\frac1{\sqrt M}
\sum_{j=1}^{M}
\mathbf r_j
\exp\left(
-\frac{2\pi i p j}{M}
\right),
\qquad
p=0,\ldots,M-1. \label{47}
\end{equation}
The inverse transform recovers the physical space:
\begin{equation}
\mathbf r_j
=
\frac1{\sqrt M}
\sum_{p=0}^{M-1}
\mathbf X_p
\exp\left(
\frac{2\pi i p j}{M}
\right),\qquad j=1,\ldots,M.
\label{48}
\end{equation}
Since the physical bead coordinates are real-valued, the Fourier modes satisfy the conjugacy relation
\[
\mathbf X_{(-p) \bmod M} = \mathbf X_p^*.
\]
Consequently, only half of the complex Fourier modes are independent.

%%%%%%%%%%%%%%%%%%%%%%%%%%%%%%%%%%%%%%%%%%%%%%%%%%%%%%%%%%%%

\subsubsection{Orthogonality of the Fourier Modes}
Since the Fourier vectors satisfy
\[
\frac1M
\sum_{j=1}^{M}
\exp\left[
\frac{2\pi i (p-q)j}{M}
\right]
=
\delta_{pq},
\]
the transformation matrix defined below
\begin{equation}
T_{pj}
=
\frac1{\sqrt M}
\exp\left(
-\frac{2\pi i p j}{M}
\right)
\end{equation}
is unitary:
\[
{TT}^\dagger= \mathbf I.
\]
Therefore, the following transformation
\begin{equation}
\mathbf X=T\mathbf {r},
\qquad
\mathbf r=T^T\mathbf X, \label{50}
\end{equation}
together with $ T$ diagonalizing the ring Laplacian $L_R$,
\begin{equation}
 TL_R  T^T
=
\operatorname{diag}
(\mu_0,\mu_1,\ldots,\mu_{M-1}).
\end{equation}
are indeed the modal transformation.

%%%%%%%%%%%%%%%%%%%%%%%%%%%%%%%%%%%%%%%%%%%%%%%%%%%%%%%%%%%%

\subsubsection{Modal Langevin Equations}

Applying the modal transformation (\ref{50}) to the Langevin equation (\ref{35}) we obtain the modal equations
\begin{equation}
\zeta(\dot{\mathbf X}_p-\mathbf U_p)
=
-k\mu_p\mathbf X_p
+ {\mathbf \Xi}_p^B, \label{52}
\end{equation}
where
\begin{equation}
\mathbf U_p
=
\frac1{\sqrt M}
\sum_{j=1}^{M}
\mathbf u_j
\exp\left(
-\frac{2\pi i p j}{M}
\right),
\label{53}
\end{equation}
and
\begin{equation}
 {\mathbf \Xi}_p^B
=
\frac1{\sqrt M}
\sum_{j=1}^{M}
\mathbf F_j^B
\exp\left(
-\frac{2\pi i p j}{M}
\right). \label{54}
\end{equation}
Hence the Langevin equations in modal coordinates read
\begin{equation}
\dot{\mathbf X}_p
=
\mathbf U_p
-
\frac{k}{\zeta}
\mu_p\mathbf X_p
+
\frac1{\zeta} {\mathbf \Xi}_p^B, \label{55}
\end{equation}
in which the modal Brownian forces satisfy, from (\ref{54}) and the statistics of the Brownian forces (\ref{37}),
\begin{equation}
\left< { {\mathbf \Xi}}_p^B(t){ {\mathbf \Xi}}_q^B(t') \right>
= 2k_BT\zeta \, \delta_{pq} \mathbf I \delta(t-t'). \label{56}
\end{equation}

%%%%%%%%%%%%%%%%%%%%%%%%%%%%%%%%%%%%%%%%%%%%%%%%%%%%%%%%%%%%

\subsubsection{Center-of-Mass Mode}
The zero translational mode satisfies
\begin{equation}
\mu_0=0,
\end{equation}
corresponding to the center-of-mass mode. With the Fourier transform convention, the associated normal coordinate is proportional to the center-of-mass coordinate:
\[
\mathbf X_0 = \frac{1}{\sqrt M} \sum_{j=1}^{M} \mathbf r_j = \sqrt M\, \mathbf R_{\rm cm},
\]
where \(\mathbf R_{\rm cm} = \frac{1}{M} \sum_{j=1}^{M} \mathbf r_j.
\)

%%%%%%%%%%%%%%%%%%%%%%%%%%%%%%%%%%%%%%%%%%%%%%%%%%%%%%%%%%%%

\subsubsection{Relaxation Times}

For the internal modes,
$
p=1,\ldots,M-1,
$
the relaxation times are, see (\ref{55}),
\begin{equation}
\lambda_p
=
\frac{\zeta}{k\mu_p}
=
\frac{\zeta}
{4k\sin^2(\pi p/M)}. \label{59}
\end{equation}

%%%%%%%%%%%%%%%%%%%%%%%%%%%%%%%%%%%%%%%%%%%%%%%%%%%%%%%%%%%%

\subsubsection{Degenerate Sine--Cosine Modes}
Because $
\mu_p=\mu_{(-p) \bmod M},
$
the Fourier modes occur in degenerate conjugate pairs.
Alternatively, a real-valued basis may therefore be constructed using cosine and sine modes:
\[
\mathbf{Co}_p
=
\sqrt{\frac2M}
\sum_{j=1}^{M}
\mathbf r_j
\cos\left(
\frac{2\pi p j}{M}
\right),
\]
\[
\mathbf{Si}_p
=
\sqrt{\frac2M}
\sum_{j=1}^{M}
\mathbf r_j
\sin\left(
\frac{2\pi p j}{M}
\right).
\]
Both have the same eigenvalue
\[
\mu_p
=
4\sin^2\left(
\frac{\pi p}{M}
\right).
\]

%%%%%%%%%%%%%%%%%%%%%%%%%%%%%%%%%%%%%%%%%%%%%%%%%%%%%%%%%%%%

\subsubsection{Constitutive Equation for the Ring Polymer}
Define the connector vectors
\begin{equation}
\mathbf Q_j
=
\mathbf r_{j+1}-\mathbf r_j,
\qquad
\mathbf r_{M+1}\equiv \mathbf r_1,
\end{equation}
and the modal configuration tensor
\begin{equation}
\mathbf C_p
=
\left<
\mathbf X_p\mathbf X_p
\right>. \label{modalconftensor}
\end{equation}
From the modal Langevin equations and the statistics of the modal Brownian forces (\ref{55} - \ref{56}),
\begin{equation}
\frac{d\mathbf C_p}{dt}
=
\mathbf L\mathbf C_p
+
\mathbf C_p\mathbf L^T
-
2\frac{k}{\zeta}\mu_p\mathbf C_p
+
\frac{2k_BT}{\zeta}\mathbf I. \label{62}
\end{equation}
With the upper-convected derivative defined in (\ref{UCD})
the constitutive equation for the configuration tensor is thus
\begin{equation}
\Lambda_p\frac{\delta}{\delta t}{\mathbf C}_p + \mathbf C_p 
=
\frac{k_BT}{k\mu_p}\mathbf I. \label{63}
\end{equation}
where
\begin{equation}
\Lambda_p
=
\frac{\zeta}{2k\mu_p}
=
\frac{\zeta}
{8k\sin^2(\pi p/M)} =\frac 12 \lambda_p \label{64}
\end{equation}
is the relaxation of mode $p$, which is exactly half of that of the internal mode.

%%%%%%%%%%%%%%%%%%%%%%%%%%%%%%%%%%%%%%%%%%%%%%%%%%%%%%%%%%%%

\subsubsection{Polymer Stress Tensor}
The polymer contribution to the stress tensor is
\begin{equation}
\boldsymbol{S}
=
\nu k
\sum_{j=1}^{M}
\left<
\mathbf Q_j\mathbf Q_j
\right>, \label{65}
\end{equation}
where \(\nu\) is the polymer number density.
Using the modal decomposition,
\[
\sum_{j=1}^{M}
\mathbf Q_j\mathbf Q_j
=
\sum_{p=1}^{M-1}
\mu_p
\mathbf X_p\mathbf X_p.
\]
Therefore
\begin{equation}
\boldsymbol{S}
=
\nu k
\sum_{p=1}^{M-1}
\mu_p\mathbf C_p.
\end{equation}
With the modal extra stress defined as
\begin{equation}
\boldsymbol{\tau}_p
=
\nu k\mu_p\mathbf C_p
-
\nu k_BT\mathbf I,
\end{equation}
then the total polymer extra stress is
\begin{equation}
\boldsymbol{\tau}
=
\sum_{p=1}^{M-1}\boldsymbol{\tau}_p,
\end{equation}
a multimode Maxwell/Oldroyd-B model, where
\begin{equation}
\Lambda_p
\frac{\delta}{\delta t}{\boldsymbol{\tau}}_p
+
\boldsymbol{\tau}_p
=
2\eta_p\mathbf D,
\end{equation}
in which the relaxation $\Lambda_p$ is given in (\ref{64}), and
\begin{equation}
\eta_p
=
\nu k_BT\Lambda_p.
\end{equation}
In the absence of solvent viscosity, the constitutive equation reduces to a multimode upper-convected Maxwell fluid, while inclusion of a Newtonian solvent contribution produces the standard multimode Oldroyd-B model.

%%%%%%%%%%%%%%%%%%%%%%%%%%%%%%%%%%%%%%%%%%%%%%%%%%%%%%%%%%%%

%%%%%%%%%%%%%%%%%%%%%%%%%%%%%%%%%%%%%%%%%%%%%%%%%%%%%%%%%%%%

\subsubsection{Comparison with Standard Rouse Chain}

For the open Rouse chain, $1-2-3-\cdots-M$
the eigenvalues are
\[
\mu_p^{\mathrm{open}}
=
4\sin^2\left(
\frac{p\pi}{2M}
\right).
\]
For the ring polymer,
\[
\mu_p^{\mathrm{ring}}
=
4\sin^2\left(
\frac{p\pi}{M}
\right).
\]
The longest relaxation times scale as
\[
\Lambda_1^{\mathrm{open}}
\sim
\frac{\zeta M^2}{2k\pi^2},\qquad
\Lambda_1^{\mathrm{ring}}
\sim
\frac{\zeta M^2}{8k\pi^2}.
\]
Hence
\begin{equation}
\Lambda_1^{\mathrm{ring}}
\approx
\frac14
\Lambda_1^{\mathrm{open}}. \label{71}
\end{equation}
The ring polymer relaxes faster because of its closed-loop connectivity.

These results are precisely those obtained by Wiest et al.~\citep{wiest1987} for the same equal-parameter ring model. Their modal relaxation times, $\lambda_j = \zeta/[8H\sin^2(j\pi/N)]$ with spring constant $H$ and $N$ beads, correspond exactly to our Eq.~(\ref{64}) under the identification $N \leftrightarrow M$ and $H \leftrightarrow k$. The zero-shear viscosity and first normal-stress coefficient derived from our general expressions,
\[
\eta_0 = \nu k_B T \sum_{p=1}^{M-1} \Lambda_p, \qquad
\Psi_1 = 2\nu k_B T \sum_{p=1}^{M-1} \Lambda_p^2,
\]
reduce, upon substituting the ring spectrum, to the closed forms
\[
\eta_0 = \nu k_B T \left(\frac{\zeta}{4k}\right)\frac{M^2-1}{6}, \qquad
\Psi_1 = 2\nu k_B T \left(\frac{\zeta}{4k}\right)^2 \frac{(M^2-1)(M^2+11)}{180},
\]
which are precisely the results of Wiest et al. (with $n \leftrightarrow \nu$ and $H \leftrightarrow k$). Beyond this symmetric limit, the present formulation generalizes their treatment to arbitrary distributions of spring stiffnesses $k_i$ and bead frictions $\zeta_i$, and further provides a closed higher-order constitutive equation for the total stress via elimination of the modal stresses.

%%%%%%%%%%%%%%%%%%%%%%%%%%%%%%%%%%%%%%%%%%%%%%%%%%%%%%%%%%%%

\subsection{General Ring Polymer with Unequal Frictions and Spring Constants}

Similarly to the symmetric ring model, let us define the Stokes friction tensor as
\begin{equation}
\boldsymbol{\Gamma}
=
\mathrm{diag}(
\zeta_1,\ldots,\zeta_M
), \label{72}    
\end{equation}
and let spring \(i\) have stiffness \(k_i\).
The overdamped equations can also be written in terms of the graph Laplacian,
\begin{equation}
\boldsymbol{\Gamma}(\dot{\mathbf r}-\mathbf L\mathbf r)
=
-\mathbf A\mathbf r
+
\mathbf F^B,    \label{73}
\end{equation}
where the weighted cyclic spring matrix is
\[
A_{ii}=k_{i-1}+k_i,
\qquad
A_{i,i+1}=A_{i+1,i}=-k_i.
\]
and the periodic boundary condition gives
\[
A_{1M}=A_{M1}=-k_M,
\]
with all other off-diagonal entries zero. The generalized eigenproblem is
\begin{equation}
\mathbf A\mathbf v_p
=
\mu_p\boldsymbol{\Gamma}\mathbf v_p,   
\end{equation}
with orthogonality condition
\begin{equation}
    \mathbf v_p^T
\boldsymbol{\Gamma}
\mathbf v_q
=
\delta_{pq}.
\end{equation}
One eigenvalue is always zero, corresponding to the translational mode of the system,
\[
\mu_0=0.
\]
Under the normalization $\mathbf v_0^T \boldsymbol{\Gamma} \mathbf v_0 = 1$, the associated modal coordinate is proportional to the friction-weighted average position, $\sum_i \zeta_i \mathbf r_i / \sum_i \zeta_i$, which reduces to the geometric centre of mass only when all bead frictions are identical.

Let \(\mathbf V = [\mathbf v_1, \ldots, \mathbf v_M]\) be the matrix of eigenvectors. The bead-position vector \(\mathbf r\) and the Brownian force \(\mathbf F^B\) are transformed to modal coordinates via
\[
\mathbf r = \mathbf V \mathbf X, \qquad 
\mathbf X = \mathbf V^T \boldsymbol{\Gamma} \mathbf r, \qquad 
\mathbf \Xi = \mathbf V^T \mathbf F^B,
\]
so that the original Langevin equation (\ref{73}) reduces to the decoupled modal form
\begin{equation}
\dot{\mathbf X}_p = \mathbf L \cdot \mathbf X_p - \mu_p \mathbf X_p + \mathbf \Xi_p, \label{76}
\end{equation}
The covariance of the transformed Brownian force follows from the fluctuation–dissipation theorem for the original noise, \(\langle \mathbf F^B(t) \mathbf F^B(t')^T \rangle = 2 k_B T \boldsymbol{\Gamma} \delta(t-t')\). Using the orthogonality condition,
\[
\langle \mathbf \Xi(t)  \mathbf \Xi(t')^T \rangle
= \mathbf V^T \langle \mathbf F^B(t) \mathbf F^B(t')^T \rangle \mathbf V
= 2 k_B T \, (\mathbf V^T \boldsymbol{\Gamma} \mathbf V) \, \delta(t-t')
= 2 k_B T \, \mathbf I \, \delta(t-t'),
\]
which shows that the modal noises are uncorrelated and have identical strength \(2k_BT\).

Using the Ito calculus rule \(\langle \mathbf \Xi_p(t) \mathbf X_p(t)^T \rangle = k_B T \mathbf I\), we obtain from Eq. \eqref{modalconftensor}
\begin{align*}
	\frac{d}{dt}\mathbf C_p
	&= \langle \dot{\mathbf X}_p \mathbf X_p^T \rangle + \langle \mathbf X_p \dot{\mathbf X}_p^T \rangle \nonumber \\
	&= \mathbf L \cdot \mathbf C_p + \mathbf C_p \cdot \mathbf L^T - 2\mu_p \mathbf C_p
	+ \langle \mathbf \Xi_p \mathbf X_p^T \rangle + \langle \mathbf X_p \mathbf \Xi_p^T \rangle \nonumber \\
	&= \mathbf L \cdot \mathbf C_p + \mathbf C_p \cdot \mathbf L^T - 2\mu_p \mathbf C_p + 2 k_B T \mathbf I.
\end{align*}
Rearranging gives
\[
\frac{d}{dt}\mathbf C_p - \mathbf L \cdot \mathbf C_p - \mathbf C_p \cdot \mathbf L^T
+ 2\mu_p \mathbf C_p = 2 k_B T \mathbf I.
\]
Recognizing the upper-convected derivative, we arrive at
\begin{equation}
\frac{\delta}{\delta t}{\mathbf C}_p
+
2\mu_p\mathbf C_p
=
2k_BT\mathbf I. \label{77}
\end{equation}

The stress is
\begin{equation}
\boldsymbol\tau
=
\sum_{p=1}^{M-1}
\boldsymbol\tau_p,
\end{equation}
with
\begin{equation}
\lambda_p
\frac{\delta}{\delta t}{\boldsymbol\tau}_p
+
\boldsymbol\tau_p
=
2\eta_p\mathbf D,
\end{equation}
where
\begin{equation}
\lambda_p
=
\frac{1}{2\mu_p}, \qquad
\eta_p
=
\frac{\nu k_BT}{2\mu_p}. \label{81}
\end{equation}
Thus, the general ring polymer remains an exact multimode upper-convected Maxwell model, with relaxation spectrum determined by
\[
\mathbf A\mathbf v_p
=
\mu_p\Gamma\mathbf v_p.
\]

\subsubsection{Constitutive Equation for the Total Stress}
It is possible to derive a general constitutive equation for the total stress $\boldsymbol{\tau}$ from those of the components $\boldsymbol{\tau}_p$. 

Define the operator for each mode 
\begin{equation}
{
\mathcal L_p (\cdot)
=
\left(1+\lambda_p\frac{\delta}{\delta t}\right){(\cdot)}.
} \label{82}
\end{equation}
Repeated applications of (\ref{82}) will need the definition of the higher-order upper-convected derivative as defined in (\ref{UCA}). Then the modal constitutive equations become
\begin{equation}
{
\mathcal L_p\boldsymbol{\tau}_p
=
2\eta_p\mathbf D.
}
\end{equation}

Define the product operator
\begin{equation}
{
\mathcal P
=
\prod_{p=1}^{M-1}
\mathcal L_p,
}
\end{equation}
and apply \(\mathcal P\) to the total stress:
\begin{equation}
\mathcal P\boldsymbol{\tau}
=
\sum_{p=1}^{M-1}
\mathcal P\boldsymbol{\tau}_p.
\end{equation}
	
Since
$
\mathcal L_p\boldsymbol{\tau}_p
=
2\eta_p\mathbf D,
$
we obtain
\begin{equation}
{
\left[
\prod_{p=1}^{M-1}
\left(
1+\lambda_p\frac{\delta}{\delta t}{\,}
\right)
\right]
\boldsymbol{\tau}
=
2
\sum_{p=1}^{M-1}
\eta_p
\left[
\prod_{\substack{q=1\\q\neq p}}^{M-1}
\left(
1+\lambda_q\frac{\delta}{\delta t}{\,}
\right)
\right] \label{86}
\mathbf D.
}
\end{equation}
Since all \(\mathcal{L}_p\) are polynomials in the same linear operator \(\delta/\delta t\) for a prescribed velocity field, they commute:
\[
\mathcal{L}_p \mathcal{L}_q = \mathcal{L}_q \mathcal{L}_p.
\]
This commutation property justifies the multiplication and rearrangement of the modal constitutive operators in the derivation of the higher-order constitutive equation. This is the exact constitutive equation for the total polymer stress.

%%%%%%%%%%%%%%%%%%%%%%%%%%%%%%%%%%%%%%%%%%%%%%%%%%%%%%%%%%%%

\subsubsection{Expanded Form}
Expanding the left-hand side of (\ref{86}),
\begin{equation}
{
\boldsymbol{\tau}
+
e_1\frac{\delta}{\delta t}\boldsymbol{\tau}
+
e_2\frac{\delta^2}{\delta t^2}\boldsymbol{\tau}
+\cdots+
e_{M-1} \frac{\delta ^{M-1}}{\delta t^{M-1}}
\boldsymbol{\tau}
=
\text{RHS},
} \label{87}
\end{equation}
where the coefficients \(e_k\) are the elementary symmetric polynomials of the relaxation times:
\[
e_1
=
\sum_{p=1}^{M-1}\lambda_p, \quad
e_2
=
\sum_{p<q}\lambda_p\lambda_q, \quad
e_3
=
\sum_{p<q<r}
\lambda_p\lambda_q\lambda_r, \quad \ldots
\]
The highest-order term is
\[
e_{M-1}
=
\prod_{p=1}^{M-1}\lambda_p.
\]
We already see an example of this when $M-1=2$ in the general trimer case, (\ref{33}). For the three-mode case,
$
M-1=3,
$
the constitutive equation becomes
\begin{align}
\boldsymbol{\tau}
+
(\lambda_1+\lambda_2+\lambda_3) \frac{\delta}{\delta t}
\boldsymbol{\tau}
&+
(\lambda_1\lambda_2
+\lambda_2\lambda_3
+\lambda_3\lambda_1) \frac{\delta^2}{\delta t^2}
\boldsymbol{\tau}
+
\lambda_1\lambda_2\lambda_3\frac{\delta^3}{\delta t^3}
\boldsymbol{\tau} \nonumber
\\
&=
2\eta_0\mathbf D
+
2\eta_1^*\frac{\delta}{\delta t}\mathbf D
+
2\eta_2^* \frac{\delta^2}{\delta t^2}
\mathbf D,
\end{align}
where the viscosity coefficients are
\begin{align}
\eta_0
&=
\eta_1+\eta_2+\eta_3,
\nonumber\\
\eta_1^*
&=
\eta_1(\lambda_2+\lambda_3)
+
\eta_2(\lambda_1+\lambda_3)
+
\eta_3(\lambda_1+\lambda_2),
\\
\eta_2^*
&=
\eta_1\lambda_2\lambda_3
+
\eta_2\lambda_1\lambda_3
+
\eta_3\lambda_1\lambda_2. \nonumber
\end{align}
Thus, a model containing \(m\) distinct nonzero relaxation times admits a minimal \(m\)-th-order upper-convected constitutive equation. For the specific case of the symmetric ring, the degeneracy \(\mu_p = \mu_{(-p) \bmod M}\) reduces the number of distinct modes, 
\[
m = \left\lfloor \frac{M}{2} \right\rfloor.
\]

%%%%%%%%%%%%%%%%%%%%%%%%%%%%%%%%%%%%%%%%%%%%%%%%%%%%%%%%%%%
\section{Linear Viscoelastic Response}

In the limit of small-amplitude deformations, the upper-convected derivative may be linearized and replaced by the ordinary time derivative. The multimode constitutive equation
\[
\Lambda_p \frac{\delta}{\delta t}\boldsymbol{\tau}_p
+
\boldsymbol{\tau}_p
=
2\eta_p \mathbf D
\]
therefore reduces to the linear Maxwell form
\[
\Lambda_p \frac{d\boldsymbol{\tau}_p}{dt}
+
\boldsymbol{\tau}_p
=
2\eta_p \mathbf D .
\]
The relaxation modulus of the ring polymer is consequently
\begin{equation}
G(t) = \sum_{p=1}^{M-1} G_p \exp\left(-\frac{t}{\Lambda_p}\right)
\end{equation}
where
\[
G_p
=
\frac{\eta_p}{\Lambda_p}
=
\nu k_B T .
\]
Since
\[
\Lambda_p
=
\frac{\zeta}{2k\mu_p}
=
\frac{\zeta}
{8k\sin^2(\pi p/M)},
\]
the linear relaxation spectrum is determined entirely by the eigenvalues of the cyclic graph Laplacian. For long rings, \(M\gg 1\), and for small mode number \(p\),
\[
\sin\left(\frac{\pi p}{M}\right)
\sim
\frac{\pi p}{M},
\]
so that
\[
\Lambda_p
\sim
\frac{\zeta M^2}{8k\pi^2p^2}.
\]
Thus the longest relaxation time scales as
\[
\Lambda_1
\sim
\frac{\zeta M^2}{8k\pi^2},
\]
and the low-mode spectrum has the usual Rouse-type \(p^{-2}\) dependence.

The corresponding storage and loss moduli are
\begin{equation}
{
G'(\omega)
=
\sum_{p=1}^{M-1}
\frac{G_p(\omega\Lambda_p)^2}
{1+(\omega\Lambda_p)^2}
}
\end{equation}
and
\begin{equation}
{
G''(\omega)
=
\sum_{p=1}^{M-1}
\frac{G_p\omega\Lambda_p}
{1+(\omega\Lambda_p)^2}.
}
\end{equation}
Equivalently,
\[
G'(\omega)
=
\nu k_B T
\sum_{p=1}^{M-1}
\frac{(\omega\Lambda_p)^2}
{1+(\omega\Lambda_p)^2},
\]
\[
G''(\omega)
=
\nu k_B T
\sum_{p=1}^{M-1}
\frac{\omega\Lambda_p}
{1+(\omega\Lambda_p)^2}.
\]
Therefore, in the linear viscoelastic regime, the ring polymer behaves as a generalized Maxwell fluid whose relaxation spectrum is precisely the spectrum of the cyclic graph Laplacian. This provides a direct measurable connection between molecular topology and oscillatory rheological response.

%%%%%%%%%%%%%%%%%%%%%%%%%%%%%%%%%%%%%%%%%%%%%%%%%%%%%%%%%%

\section{Concluding Remarks}
In this work, we developed a graph-theoretic formulation of ring-polymer Langevin dynamics and its associated viscoelastic constitutive equations. Starting from overdamped bead--spring dynamics, the polymer connectivity was represented explicitly through graph Laplacians, whose spectral properties determine the internal relaxation modes of the system. This formulation provides a direct connection between polymer topology, modal relaxation spectra, and macroscopic constitutive behavior.

The trimer model was first examined as the simplest nontrivial closed polymer network. In the symmetric case, the internal deformation subspace was shown to be isotropic, producing degenerate internal modes and therefore a single viscoelastic relaxation time despite the existence of multiple springs. This degeneracy arises directly from the rotational/permutational symmetry of the triangular topology. When the symmetry is broken through unequal spring stiffnesses or unequal Stokes frictions, the degeneracy splits and the constitutive behavior becomes intrinsically multimode. The resulting generalized eigenvalue problem was shown to possess strictly positive internal eigenvalues because of the positive-semidefinite structure of the spring energy and the positive-definite nature of the friction tensor.

The analysis was then generalized to ring polymers consisting of an arbitrary number of beads with periodic connectivity. The cyclic graph Laplacian was diagonalized exactly by discrete Fourier modes, leading to explicit modal Langevin equations and closed-form expressions for the relaxation spectrum. The modal configuration tensors were shown to obey upper-convected Maxwell-type evolution equations, and the polymer stress was demonstrated to be a multimode upper-convected Maxwell fluid whose relaxation spectrum is determined entirely by the eigenvalues of the cyclic graph Laplacian.

A principal result of the present work is the derivation of closed constitutive equations for the total polymer stress. By eliminating the modal stresses, it was shown that an m-mode ring polymer generates an m-th order upper-convected constitutive equation whose coefficients are elementary symmetric functions of the modal relaxation times. In this manner, the constitutive structure emerges directly from the spectral structure of the underlying polymer connectivity graph. The formulation therefore establishes an explicit topology--spectrum--constitutive correspondence for bead--spring polymer systems.

The present analysis has been restricted intentionally to overdamped Hookean bead--spring models to expose the underlying spectral structure as transparently as possible. Effects such as excluded-volume interactions, chain uncrossability, knot conservation, threading, hydrodynamic interactions (Zimm dynamics), and entanglement/melt constraints are not included. The framework nevertheless suggests several natural extensions, including hydrodynamic interactions, finite extensibility, inertial effects, nonuniform network topology, branched and star polymers, and more general polymer graphs. Several of these, arbitrary bead--spring topologies, weighted springs, and unequal frictions, are already implemented in our interactive web tool at \url{https://yetingjlu.github.io/GraphPolymer/} (commit cc542bbd40fa3c93168e1a0652a0fa9ae2f99953, accessed on 8 August 2026, distributed under the MIT License), where the reader can select any architecture and obtain the full pipeline output in real time. Since the governing relaxation spectrum is fundamentally determined by graph-Laplacian structure, the present approach may provide a useful bridge between spectral graph theory, stochastic polymer dynamics, and continuum viscoelastic constitutive modeling. In addition, it suggests that viscoelastic constitutive spectra may be viewed fundamentally as spectral invariants of polymer connectivity graphs. In this interpretation, polymer topology determines the graph Laplacian, the graph Laplacian determines the relaxation spectrum, and the relaxation spectrum determines the constitutive hierarchy. This viewpoint may provide a useful conceptual framework for more general polymeric networks, including branched polymers, transient networks, active filament systems, and architectured soft materials.
soft materials.

\bibliography{references.bib}

\end{document}